%% file: main.tex
\documentclass[sigconf,nonacm]{acmart}

\AtBeginDocument{%
  }

\usepackage[T1]{fontenc}
\usepackage[utf8]{inputenc}
\usepackage{booktabs}
\usepackage{tabularx}
\usepackage{array}
\usepackage{ragged2e}
\usepackage{graphicx}

\newcolumntype{Y}{>{\RaggedRight\arraybackslash}X}
\title{Invisible Repair Work in Live Lectures: Where AI Can Augment the Lecturer--Student Loop}
\subtitle{A Paired Interview Study of Seven Lecturer--Student Dyads in Undergraduate Art and Design Lectures}

\author{Lai Wei}
\orcid{0000-0002-5476-5450}
\authornote{Corresponding author.}
\affiliation{%
  \institution{The Hong Kong Polytechnic University}
  \department{Department of Language Science and Technology}
  \city{Hong Kong SAR}
  \country{China}}
\email{cbs-lai.wei@polyu.edu.hk}

\author{Sark Pangrui Xing}
\orcid{0000-0002-2273-4772}
\affiliation{%
  \institution{The Hong Kong Polytechnic University}
  \department{School of Design}
  \city{Hong Kong SAR}
  \country{China}}
\email{sark.xing@gmail.com}

\author{Kenny K. N. Chow}
\orcid{0000-0002-8368-0157}
\affiliation{%
  \institution{Hong Kong Baptist University}
  \department{Department of Interactive Media, School of Communication}
  \city{Hong Kong SAR}
  \country{China}}
\email{knchow@hkbu.edu.hk}

\renewcommand{\shortauthors}{Wei, Xing, and Chow}

\begin{document}

\begin{abstract}
Educational AI specifies teaching as tutoring and explanation that can be
scaled out of the live hour. The repair that holds a live lecture together
leaves little public trace. Sensing and teacher-facing tools can already
collect traces and raise what the instructor sees; that seeing still has to
become a teaching move that keeps both sides in the same field. In seven
matched lecturer--student dyads in undergraduate art and design, with paired
interviews of a shared lecture, we follow that repair from both sides of one
hour. When uptake cues thinned, lecturers tightened delivery to keep the
session coherent, and that tightening closed openings for clarification.
Students then repaired through peers, external media, and notes the lecturer
never saw. We attach AI as a hub on the lecturer--student loop at the three
breaks in that sequence: cue surfacing, repair return, and multimodal
coherence support. Two further placements follow: carrying part of the slide
explanation so the lecturer can stay with the room, and after class, turning
private repair into material for the next session. This specifies for HCI an
attachment problem in live multimodal teaching: where a system should sit in
the lecturer--student loop so that this repair remains available to those who
currently perform it.
\end{abstract}


\maketitle
\hypersetup{
  pdftitle={Invisible Repair Work in Live Lectures: Where AI Can Augment the Lecturer--Student Loop},
  pdfauthor={Lai Wei and Sark Pangrui Xing and Kenny K. N. Chow},
  pdfsubject={Accepted manuscript, arXiv version},
  pdfkeywords={invisible labor, articulation work, repair work,
    multimodal friction, teaching augmentation, classroom orchestration,
    lecturer--student dyads}
}

\input{body_exact}

\input{references_exact}
\end{document}

%% file: body_exact.tex
\section{Introduction}

Recent work on AI in education treats tutoring, grading, and explanation as tasks that can be scaled out of the classroom \cite{selwyn2019should,selwyn2022future}. Across this literature, tutoring is treated as a modular task whose parts can be unbundled. Live lectures keep speech, slides, and material reference in time with student uptake. In undergraduate art and design lectures, speech, slide, and worked example occupy the same session. When a lecturer turns toward a slide and refers to it loosely, saying something like `this one' or `that example', the meaning is distributed across speech, image, and the student's own imagination, and the cohesion of the session depends on these channels staying close enough together that the student can keep up.

The work of keeping those channels together is invisible. Lecturers continuously repair misalignments: between what was said and what is on the slide, between the example and the abstract concept it is meant to anchor, between their own affective state and the register the room expects. Students perform their own repairs on the other side: turning to a peer, taking a note for later, opening a search tab. Most of this work is not what either side would describe as ``teaching'' or ``learning,'' but without it the lecture would lose its hold. Articulation work \cite{star1999layers,suchman1987plans} names this background labor. Suchman later treated the same problem as making work visible \cite{suchman1995making}. Conversation analysis describes how speakers fix breakdowns in mutual understanding in real time \cite{schegloff1977preference}.

We examine where this labor accumulates in the lecture, and what happens when it fails. We pair each of seven lecturers with one student from the same hour and interview the two sides separately, about fourteen hours in all. That labor is a coordination problem. The work that keeps speech, slides, and student uptake aligned is hard to specify in advance, and a system that takes only the spoken or slide channel as input would miss most of it. We look at how a system can support that labor without taking it out of the lecturer--student relation. Orchestration research already treats live teaching as the coordination of people, tools, and channels, and names synergy as the alignment of those elements in the room \cite{dillenbourg2010technology,dillenbourg2013design,prieto2015orchestration}. Sensing already collects speech, pose, and gaze in university lectures \cite{ahuja2019edusense,raca2016sleepers}. In these lectures students already leave the hour to find something they can apply. Those traces have mostly been raised for one side. A system still has to turn them into a teaching move that keeps both sides in the same field. Small breakdowns at the seam of speech, slide, and material reference are multimodal friction. Educational AI for live lectures can support that repair while it remains with the lecturers and students who currently perform it.

\section{Related Work}

\subsection{Invisible Labor and Articulation Work}

Suchman showed that cooperative work is sustained by adjustments that formal task descriptions leave out \cite{suchman1987plans}. Star and Strauss named the continuous effort of aligning tasks, people, and tools articulation work, and treated it as the background that makes other activity legible \cite{star1999layers}. Automation proposals that describe a job by its visible outputs miss that background first. Teachers' data work around classroom surveillance is a recent educational case \cite{lu2021data}.

Education has named related coordination: classroom orchestration \cite{dillenbourg2010technology,dillenbourg2013design}, the synergy of tools, activities, and people already in the scenario \cite{prieto2015orchestration}, teacher work in technology-rich classrooms \cite{holstein2017intelligent}, teaching as iterative meaning-making \cite{laurillard2012teaching}, and pedagogical space as a network of lecturers, students, seating, and equipment \cite{wei2022who}. Conversation analysis names repair as the moves through which speakers fix a breakdown in shared understanding \cite{schegloff1977preference}. We use repair for that class of work in the multi-channel lecture, where trouble can sit in speech, on the slide, or in the affective register.

Cooperative design treats the work of the people who will use a system as a design resource \cite{ehn2008participation,greenbaum1991design}, and Bødker's third-wave commentary asks the field to take everyday meaning-making as it is lived \cite{bodker2006thirdwave}. Repair work in lecture settings is the core of the live session, and AI is of interest insofar as it helps lecturers and students keep doing this repair.

\subsection{Multimodal Teaching in Creative Disciplines}

Teaching has been studied as embodied and as multimodal \cite{wei2024animated,wei2022interface,wei2023perceive,wei2023when,wei2026grounding}. Multimodal social semiotics places communicative labor across channels, so that no one channel carries the whole meaning \cite{jewitt2006technology,kress2010multimodality,ohalloran2004multimodal}. Goodwin's professional vision names competent seeing as organized around a shared visual field \cite{goodwin1994professional}. In art and design higher education, explanation proceeds through worked examples, materials, and demonstration \cite{kvellestad2021working,shreeve2010kind}. Students are taught to look as well as to listen. The same coordination of speech and visual reference has been written as a constraint on AI guidance in software teaching \cite{poh2026showit}.

The pedagogy is not primarily propositional. Much of what is conveyed is the relation between an example and a concept, or the way an artifact is to be looked at. Those relations are hard to take from one channel, and a system that reads only text will miss them. We treat the lecture's multimodal field as a site where friction accumulates and where repair has to be done.

\subsection{AI in Education: Replacement and Teacher-Facing Support}

Many studies on AI in education have been organized around replacement \cite{selwyn2019should}. Selwyn's later commentary finds that this emphasis has hardened \cite{selwyn2022future}. Teachers working with generative tools review, repair, and often rewrite the output \cite{selwyn2025prompting}. Williamson and Eynon trace the present wave to older assumptions that teaching is content delivery \cite{williamson2020historical}. Educators remain under-represented in the reviews \cite{zawacki2019systematic}, and debates about large language models turn on oversight, reliability, and situated judgment \cite{kasneci2023chatgpt}. Work on human--AI interaction stresses interpretable support, calibrated trust, and preserved agency \cite{amershi2019guidelines}. A system, on this account, supports the people who are already doing the work.

A system can support some parts of a lecture. Other parts rest on judgment in the room. Holstein and colleagues argued that classroom AI is most useful when it amplifies what teachers already do \cite{holstein2017intelligent,holstein2019codesigning,holstein2022designing}. The TA Framework names the bandwidth and timing constraints \cite{an2020ta}. Wearables and dashboards raise what the teacher can see and leave the move to the teacher \cite{holstein2018classroom,holstein2019codesigning,vanleeuwen2019what}. Co-orchestration shares control with the teacher \cite{yang2023pairup}. CodeAid recorded the cost of always-on support during live instruction \cite{kazemitabaar2024codeaid}. These systems start from a tool already in the room. Outside that starting point is repair that has left the lecturer's view, and a teaching move that would bring both sides back into the same field.

\subsection{Classroom Sensing and the Shared Field}

Sensing and multimodal learning analytics already collect traces of live teaching. EduSense brings together speech, pose, hand-raise, and gaze at university lecture scale \cite{ahuja2019edusense}. Audience motion lags when attention drops \cite{raca2016sleepers}. Engagement has been estimated from facial expression \cite{whitehill2014faces}, and from face, posture, and gesture together \cite{grafsgaard2014additive}. Multimodal analytics have been argued for open-ended tasks in which students produce their own artifacts \cite{blikstein2016multimodal}. Student--student synchrony has been measured in a high-school class \cite{dikker2017brain}, and a student--teacher lag of about 300 ms has predicted later learning \cite{davidesco2023synchrony}. Those measures describe following. They are not a live classroom feed.

What those systems have mostly produced is a display for one side. Teacher-facing dashboards and wearables raise what the instructor can see \cite{holstein2018classroom,holstein2019codesigning,vanleeuwen2019what}. Student-facing dashboards report traces back to learners, largely online \cite{bodily2017dashboards}. A smaller set of live systems keep both sides in the session: learners annotate a transcript or a slide, and the instructor sees an aggregate and pauses to answer \cite{fang2024edulive}. Teacher noticing includes shaping an interaction that makes student thinking available \cite{vanes2021expanding}. Raised awareness still has to become a teaching move in the shared field.

Digital backchannels and audience response systems already carry a student message, a rating, or an answer tally in the live session \cite{baron2016backchannel,du2012augmenting,kay2009examining,pohl2011introducing,wood2020systematic}. Backstage lets a student post without a name, rate a message, mark the pace, and answer a short quiz, with one aggregate for the lecturer \cite{pohl2011introducing}. In the systems Kay and LeSage review, answers return as a chart the instructor and the class can both see \cite{kay2009examining}. Wood and Shirazi review that technology from the student side in higher education \cite{wood2020systematic}. Du, Rosson, and Carroll ran a public backchannel for fifteen weeks in two undergraduate classes \cite{du2012augmenting}, and Baron, Bestbier, Case, and Collier-Reed followed a backchannel in a university classroom \cite{baron2016backchannel}. For these lectures, a return of that kind is repair when the cue stays off the slide and private student work comes back as something the lecturer can show.

\subsection{HCI for Collaborative Pedagogy}

Creativity-support tools are judged by whether they sustain process, reflection, and coordination, with the artifact as only one measure \cite{frich2019mapping,shneiderman2007creativity}. Constructive alignment treats teaching as coordination among intended outcomes, activities, and observable cues \cite{biggs1996constructive}. Misaligned channels add demand that does not serve the material \cite{mayer2005cognitive,sweller1988cognitive}. Comprehension also tracks how readable the participation cues are \cite{garrison2000critical}. Across these strands, the unit shifts toward the dyad in a multimodal exchange.

Observational work on teacher--student pairs teaching design software treats modality choice as a constraint on AI tutors, written from what the software session already shows \cite{poh2026showit}. In the live lecture, what each side says of the hour has to be recovered with both sides, including whether speech, slide, and uptake stayed aligned.

\section{Method}

The study is qualitative and dyadic: each lecturer is paired with a student from one shared lecture, so repair can be compared from both sides of the same hour.

\subsection{Study Design and Positioning}

We read the interviews for where invisible repair work appears in the lecture, and for how participants described that work being triggered, performed, and absorbed. The coding follows reflexive thematic synthesis in a hybrid form \cite{braun2006using,braun2021thematic}. Repair-oriented categories came from articulation work and interactional repair. Sub-themes, including tightening and the triggers that surface it, came from comparison across dyads. The unit of analysis is the paired transcripts of the shared hour.

\subsection{Participants and Pairing}

Fourteen participants formed seven matched lecturer--student dyads (Table 1). In each dyad a lecturer is matched with one student from that lecturer's focal session. That student had volunteered before the session and had sat in the front row, where about five students sat. The class in that session had about 25 to 35 students. We checked the recording so that the paired student was present in that hour and in a listening posture, before the interviews. The student in each dyad is one student-side report of that hour. The comparison is between the two reports of the same lecture. Lecturers taught undergraduate design and art history, with one to ten years of teaching. Six of the seven students were undergraduates in art or design; one was an undergraduate in English. English was the second language for all student participants, and that fact stays as context. Each dyad shares the initial of its pseudonyms (Adam--Apple, Brian--Belle, Carla--Chris, Diana--Dolly, Ethel--Ella, Flora--Frankie, Georgie--Gill).

The seven focal sessions covered a range of undergraduate art and design topics, all delivered in English. Each lecturer--student pair is anchored to a specific shared session. Within-dyad comparison, meaning the pairing of one lecturer's interview with the corresponding student's interview of the same session, is our primary unit of analysis. Cross-dyad comparison is secondary: it checks whether a within-dyad pattern recurs across cases.

\begin{table}[t]
\centering
\small
\caption*{\textbf{Table 1.} Participant dyads. Each dyad pairs a lecturer with one student drawn from that lecturer's focal observed session. Pseudonyms share an initial within each dyad to preserve case linkage through the analysis.}
\begin{minipage}{\linewidth}
\centering
\begin{tabular}{@{}llll@{}}
\toprule
\textbf{Dyad} & \textbf{Lecturer} & \textbf{Student} & \textbf{Student major} \\
\midrule
D1 & Adam & Apple & Art / design \\
D2 & Brian & Belle & Art / design \\
D3 & Carla & Chris & Art / design \\
D4 & Diana & Dolly & Art / design \\
D5 & Ethel & Ella & Art / design \\
D6 & Flora & Frankie & Art / design \\
D7 & Georgie & Gill & English \\
\bottomrule
\end{tabular}
\end{minipage}
\end{table}

\subsection{Data Collection}

We used two complementary streams of data. Lecture observation came first: we video-recorded the seven focal sessions, approximately one hour each. One researcher was present in each room to keep recording unobtrusive. Lecturer and students continued the session as they ordinarily would. We screen-recorded the online sessions. The sessions followed a lecture format: the lecturer spoke for most of the session and students remained in seated, listening posture. We excluded interactive-format classes.

The second stream was paired semi-structured interviews. Each participant completed a separate one-hour interview, one-to-one with the researcher, within a week of the focal session. The two interviews took place in different rooms, and the two participants were not in the room together, so each dyad contributed two hours. Each interview covered all of the open-ended questions, about fifty, organized around teaching and learning behaviors, attention and working memory, social perception, and specific moments from the session. The audio recording supplied the transcript, and each spoken turn carries a timestamp. The researcher corrected that transcript against the recording. English was a second language for all student participants. In the excerpts we retain their phrasing and use square brackets only for short editorial insertions (for example, ``desert [zone out]'' or ``[on slides]''), with elided material marked ``[\ldots{}]''. No word inside quotation marks has been paraphrased or added.

\subsection{Analytic Strategy}

We analyzed the transcripts thematically, with attention to repair. Three dimensions organized the codes, from the articulation-work and interactional-repair literature: what alerted the participant that something had drifted, what they did in response, and the affective register of that move. Sub-themes came from the participants' own language. We then paired the codes inside each dyad, so a lecturer's trigger could be set against the student's account of that session.

We stabilized the themes within each role, then contrasted them inside each dyad, so the two interviews of one session could converge, diverge, or speak past each other. Cross-dyad comparison came after that within-dyad stage. It checks whether a within-dyad claim recurs. It does not generate the claim. A mechanism-level claim needed support from more than one dyad and from both roles. Disconfirming traces stayed in, and they bound where a pattern held. Two coders reconciled labels through discussion.

\subsection{Ethics}

The study was approved by the institutional research ethics committee (HSEARS20210715002). Participants gave informed consent for session recording and for the interviews. We stored recordings and transcripts on institutional servers accessible only to the research team. The interviews invited both what was difficult and what was working. The dyadic design supports paired comparison of lecturer and student talk about one shared session.

\section{Findings}

We organize the findings as invisible repair work, read from the two interviews of one shared session. Lecturers' self-repair comes first (4.1), then the points where speech, slide, and material pull apart (4.2), then tightening (4.3), then student repair in channels the lecturer rarely sees (4.4). A cross-dyad pass (4.5) and the affective layer (4.6) follow.

\subsection{Repair as Background Work: Lecturers Managing Their Own Continuity}

Lecturers performed continuous self-repair through each session and described it as largely unconscious. Pedagogy already treats that pacing, affect, and recovery as improvisation in the moment \cite{sawyer2004creative}, as knowing-in-action when a move misfires \cite{schon1983reflective}, and as emotion regulation in the room \cite{sutton2004emotional}. Lecturers called the work something they do not think about, and the session depends on it. Read against the paired student interview of the same hour, that self-repair sets what students can see, and it is the resource tightening later draws on (Section 4.3).

Forgetting was the most explicit trigger. Diana said, ``I'll tell them, I forgot what I want to say, then [\ldots{}] sometimes I can recall, I continue; sometimes I got stuck I couldn't, I'll just move on to the next topic. And I tell them [\ldots{}] I'm going to tell them when I remember them.'' She names the lapse to the students. She does not cover it in silence.

Pacing was a second register, used when something important had slipped. Adam said that for an important concept ``I may consciously slow down a little bit. Otherwise, I may just keep going on with this thing,'' and also, ``I don't think about the pacing that much.'' Carla said, ``I don't think about it, maybe just unconsciously [happen].'' The slowing surfaces when a concept needs more room.

Affect regulation was a third register. Diana said, ``I was trying [\ldots{}] to block my own emotion. All my own lecturing, I'm trying to put [my] own emotion outside of it.'' Brian called the same stance a professional default: ``I think you always have to be professional.'' Lecturers monitored what they said and how they appeared while saying it.

These three registers are background work. They do not appear on the slide or in the plan, and a student would not name them as what was taught. Lecturers report the work as unconscious, so a lesson plan does not show it. Pacing, affect, and recovery draw on a limited pool of attention. Tightening, in Section 4.3, reallocates that pool.

\subsection{Friction in the Multimodal Field: Where Speech, Slides, and Reference Pull Apart}

Art and design lectures are populated by multimodal artifacts: slides, images, photographic examples, screen demonstrations, and on-the-fly references to physical objects. Both lecturers and students described attention as oscillating among three primary visual focal areas (slides, lecturer, and students themselves) and as readily interrupted by the wider physical environment. Friction surfaces at the joints between these elements.

The clearest form was the speech--slide split. Lecturers said they used slides as memory aids, and that this use pulled attention away from students. Diana said, ``I look at slides, because I don't exactly remember everything on the slide.'' Brian said, ``If I'm expecting something a bit complicated, I need to look at my slide. But maybe I look at my slides for a few seconds, then, I look at students. It's more important to look at their faces.'' The eye line moves from the slide back to the room. Each move recovers content, then reciprocity.

Students described the split from the other side, and it was not uniform. A minority (3/7) named speech as their primary anchor. Apple said, ``Slides is important, but I think what is more important is the person who is talking.'' Dolly said some slides still ``need to be explained by the teacher, because some of them he wrote very briefly [on slides].'' Other students anchored on the slide, more often when it was dense or the idea was already familiar. The lecturer cannot tell, in the moment, which anchor a student is using. Students also depended on a visual highlight (6/7). Only two lecturers described designing for that highlight.

A second source of friction was the gap between an abstract claim and a concrete example. Both groups treated the example as the scaffold, and both described the breakdown when the example was missing or the slide was too dense to anchor. Chris described a slide that projected an entire article, so the points did not stand out and ``their thoughts may be more disordered.'' Ella said that without pictures there was ``no way to get [it].'' When the example fails, students described losing the thread, and the lecturer often has no sign that this has happened.

A third source of friction was the room itself. Noise, peer behavior, and personal devices took repair time. Dolly described a small noise that led the lecturer to stop, ask for quiet, and then run late. Flora said that students ``just look at their own computer, which is quite annoying.'' The lecturer sees that behavior and carries it as part of the session's load. Some of the activity is already in view. What stays unavailable is whether the visible act is repairing one gap, and which gap.

We use multimodal friction for the points at which speech, slide, and material stop reinforcing each other. Noise, peer behavior, and personal devices take repair time as interruptions of the session. Friction is what repair work is for. Where it is well repaired, students continue to follow; where it is poorly repaired, drift sets in.

\subsection{Tightening: When Coherence Crowds Out Clarification}

When friction accumulates and student uptake becomes harder to read, lecturers described a response we call tightening. Tightening covers a family of moves that all share the same logic: protect the coherence of the lecture by reducing variability. In practice, lecturers reported staying closer to the slide, reducing improvisation, suppressing affect more strongly, and continuing through the planned sequence, with fewer pauses to check.

Tightening does not require the lecturer to confirm a breakdown they cannot see, and it keeps the visible structure of the session. Several lecturers described moments when tightening was the default. Brian framed his responsibility as coverage: ``I need to show what the students are gonna to have, what is the knowledge that I'm gonna convey to them, what concepts we're going to see [in] a class.'' The slide deck holds still, and the room does not.

\begin{figure*}[t]
\centering
\includegraphics[width=4.6in]{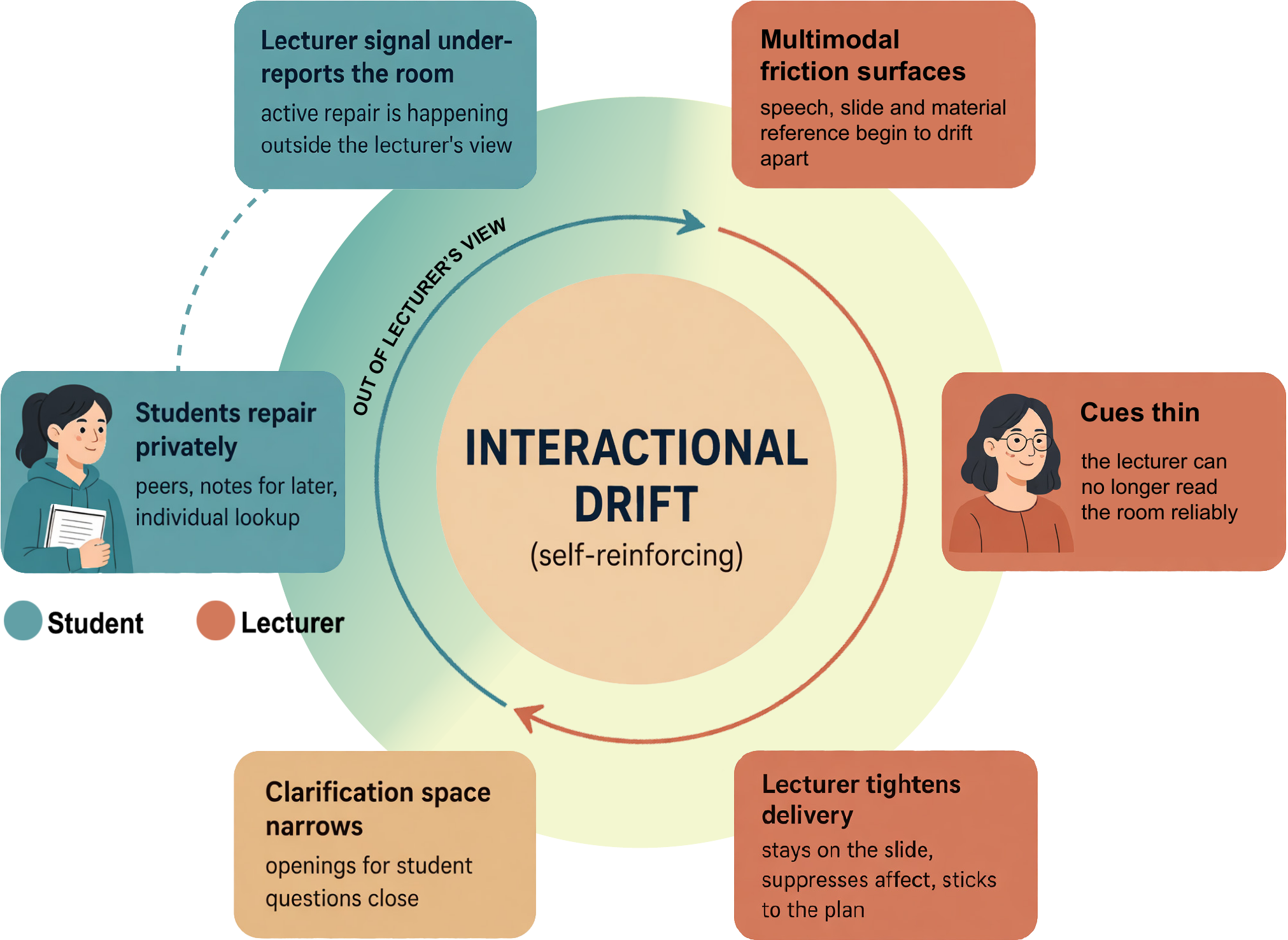}
\caption*{\textbf{Fig. 1.} Interactional drift cycle. Read from the paired interviews, multimodal friction, tightening, and private repair form a six-step pattern in which each side's report makes the other less legible. Two steps, private repair and the under-reported room signal, sit outside the lecturer's view.}
\end{figure*}

In the interviews, tightening makes delivery easier for lecturers. Staying with the slide and the plan takes less from them than improvising with the room. Their attention turns inward, and the look that would prompt elaboration drops away. Adam described the other move. When he saw that a part of the slide was holding attention, ``I may elaborate a little more.'' Elaboration depends on that look. Lecturers described the two moves together. As tightening protects continuity, uptake becomes harder to read, and tightening remains the safer default. The interviews do not order the two moves inside one episode.

Students described the receiving end without using the name. Belle said of Brian's session, ``in fact, Brian, his class is a little boring \ldots{} he basically reads slides, he said to himself, he didn't communicate with us.'' Ella said, ``I was more accustomed to looking at the slides on my computer, if the teacher talks about the next page, I can jump by myself \ldots{} the teacher has never looked at us, he is watching the slides.'' She reads the slide on her own screen, and the shared sightline drops.

The paired interviews configure interactional drift (Figure 1): the interactional field narrows as the hour goes on. Lecturers sensed a thinner response and tightened. Students sensed the tightening and repaired out of view. Neither side described the drift as a plan. Diana said, ``sometimes you got other stuff to distract you, sometimes it's caused by the students on the site and you could suddenly lose your train of thoughts because they're doing something right in front of your eyes and you couldn't follow yourself.'' The students' visible behavior becomes the lecturer's distraction, which becomes the lecturer's repair, which becomes the students' experience of the lecture.

\subsection{The Student Side of Repair: Strategies Outside the Lecture Frame}

Student interviews showed a parallel pattern. Students performed substantial repair labor, and much of it moved through channels the lecturer could not see. Peer talk, note-taking, and relating to prior experience are well-documented sites of learning \cite{plimmer2006peer,topping2005trends}. In our material, when the lecture's own uptake signals thin, this same set of channels also carries repair that never returns to the lecturer's view.

Peer talk was the most consistent student channel. Dolly described asking a classmate, ``I don't understand this, can you explain?'' Frankie described exchanging ideas with classmates in order to ``find a more accurate direction.'' Explaining a point to a peer can produce durable gains for both partners \cite{plimmer2006peer,topping2005trends}. In our material the exchange also ran alongside the lecture. The lecturer sees a room that is not asking. The room is holding a repair conversation that tightening does not register.

External media was the second channel. Apple described searching on YouTube when a concept did not land, then recognizing ``a game development software.'' Frankie described using video for ``very specific steps.'' The search continues the student's work outside the shared channel. In the live session the lecturer cannot see that the student has left, and cannot build on what the student found.

Note-taking was a third channel. Belle described writing down points and artists she would need later, because ``It will be more convenient when I want to find it.'' Dolly described typing examples and explanations that were never put on the slide. The repair is deferred, and the student records enough to recover the point after the hour.

A fourth channel was prior experience. Apple said, ``Because the concepts we learned are similar, then I will build on what we learned before to understand what we are learning in that class.'' Belle said, ``some knowledge is difficult for me to explain, but some of the examples he [lecturer] said, I may experience before.'' This repair stays in the student's head.

Question-asking to the lecturer was named less often. Three of seven students reported it as a routine strategy, compared with all seven who named peer talk. Four of seven lecturers reported routinely asking students questions. The repair channel most legible to the lecturer (asking a question) is used by fewer students than the channels the lecturer has least access to (peers, external media, notes, prior knowledge). Drift becomes self-reinforcing because the most active student repair sits outside the lecturer's field of view. Table 2 reports the channels that could be counted across both roles.

\begin{table*}[t]
\centering
\small
\caption*{\textbf{Table 2.} Cross-role distribution of repair channels reported in interviews (counts out of 7 lecturers and 7 students). The right-hand column flags the asymmetry direction. Counts are drawn from the coded interviews and show how often a channel surfaced for the seven lecturers and seven students.}
\begin{minipage}{\linewidth}
\centering
\begin{tabularx}{\textwidth}{@{}>{\RaggedRight\arraybackslash}p{5.0cm} >{\centering\arraybackslash}p{2.35cm} >{\centering\arraybackslash}p{2.35cm} >{\RaggedRight\arraybackslash}X@{}}
\toprule
\textbf{Repair channel} & \textbf{Students (N/7)} & \textbf{Lecturers (N/7)} & \textbf{Asymmetry direction} \\
\midrule
Discussing with peers\newline (during / after lecture) & 7/7 & 7/7 & Symmetric salience; functions differ across roles \\
Relating new content to prior knowledge & 5/7 & --- & Largely student-side \\
Note-taking for later repair & 5/7 & --- & Student-side \\
Slides used as memory aid /\newline cognitive anchor & 3/7 & 6/7 & Strongly lecturer-side \\
Asking the other party questions in session & 3/7 & 4/7 & Named by fewer students than peer talk \\
Honestly announcing forgetting / moving on & --- & 4/7 & Lecturer-side \\
Intentional pacing slow-down & --- & 3/7 & Lecturer-side \\
Performing professional composure & --- & 2/7 explicit & Lecturer-side; 5/7 implicit in style \\
Visual highlight on slides\newline (perceive / design) & 6/7\newline perceive & 2/7 design & Mismatch: students rely more than lecturers design for \\
\bottomrule
\end{tabularx}
\end{minipage}
\end{table*}

\subsection{Cross-Dyad Patterns and Disconfirming Traces}

The four registers above appeared, in varying intensity, across all seven dyads. We also looked across the dyads for where the pattern varied or failed. Two kinds of variation stood out.

Lecturer style varied, with Brian announcing the planned arc and leaning on coverage. Flora turned difficult sociological terms into ``simple words that will be understood by [the] designer.'' Narrative-leaning lecturers seemed to provide more anchors even when the room thinned, which gave their paired students more material to repair from. Coverage-leaning lecturers kept the structure and left fewer public openings. The two styles set different places for the repair to accumulate.

Delivery condition varied, and reports of exhaustion and of losing eye contact were more prominent when the lecturer addressed a screen and the students were not in the room (Brian, Diana). With split audiences, lecturers described attention as fragmenting. Lecturers who moved between configurations across the term (Adam, Ethel) described a different repair load for each.

Disconfirming traces also mattered: high structural clarity sometimes sat with disengaged students, and an explicit invitation sometimes failed. Georgie described asking for examples and then having to fill the silence. No single tactic consistently converted tightening into re-alignment across the dyads. Repair depended on whether the invitation arrived while mutual inference could still update.

\subsection{The Affective Layer: Embarrassment, Exhaustion, and Professional Composure}

Repair work is not affectively neutral. Across our dyads, lecturers and students described affective stakes that shaped both whether repair was attempted and what form it took.

Both lecturers and students reported embarrassment. Adam said that if students gave no response, ``I would feel very embarrassing, if it is face to face.'' Georgie described the parallel cost of asking questions that students cannot answer: ``when I directly asked my classmates [students] to give examples, I was nervous at the moment, because they may not be able to give answers, but my head should be trying to see if there is something in my database to fill the question.'' Asking makes a lack of uptake visible. Tightening protects against that visibility.

Students reported the same risk from the other side. Belle said, ``I'm embarrassed to desert [zone out] in front of peers, because it seems [dis]respect[ful] to her, but if it's an online class she can't see, then I don't respect her that much.'' When the response is visible, both sides spend more effort on looking engaged.

Lecturers and students reported exhaustion as a condition of the lecture as a form. Brian described sessions of two or three hours, ``just talking for two or three hours to the screen.'' All seven students and four of seven lecturers said that fully controlling their behavior across the session is unrealistic. Flora said, ``I think teaching style has something to do with a person's personality.'' The repair is done by tired people, and its shape is also set by who the lecturer is when tired.

Professional composure worked the other way. Carla said, ``I also tried to look at my own performance, if I'm being my own expertise, I'm very conscious about the things.'' Composure keeps the lecturer's visible self steady, and it spends attention that would otherwise go to the room.

Repair in these lectures is cognitive, material, and affective, and the lecture's formal structure does not name it.

\section{Discussion}

Creative-discipline lectures are held together by repair that both sides perform and that the slide deck and the lesson plan do not capture. Interactional drift is the pattern the two interviews of one hour form, and the attachment question is where a system sits on that pattern. When friction accumulates faster than it can be repaired, lecturer tightening and student private repair each reduce the other's legibility. The signal lecturers tighten against under-reports the room.

\subsection{The Sociotechnical Boundary}

The lecturer--student relation is where this repair is done. The live hour still depends on someone noticing a glance away, a confused expression, or a slide that has run too long, and choosing a move that fits. This is articulation work in the sense Suchman and Star describe \cite{star1999layers,suchman1987plans}. Both sides already do the repair. AI can support that relation so those moves take less effort, and so residual repair does not accumulate unseen on either side.

\subsection{Designing AI as a Mediation Layer}

The same findings license more than one placement. We develop one in detail: AI as a hub on the lecturer--student loop (Figure 2). Two further orientations are named at the end of this section. The hub attaches where the drift cycle breaks, at cue surfacing, repair return, and multimodal coherence.

Figure 2 names, for each break, the lecture state, what comes in, what the layer does, and how that output is shown. A face-level dashboard would enter the same affective economy that drives tightening, because in our material both sides already treat visible attention as costly. A student-facing restatement, where it is used, is drawn from the lecturer's materials and leaves a trace she can see \cite{fang2024edulive}. Teacher noticing includes shaping an interaction that makes student thinking available \cite{vanes2021expanding}. That shaping, and the repair at the speech--slide seam, are techniques the lecturer already knows \cite{laurillard2012teaching}. The layer reduces the effort of selecting the move \cite{holstein2022designing}. The lecturer still performs it.

The first priority is cue surfacing without taking over coverage. Lecturers in our material tightened when they could no longer read the room, so the hub raises whether uptake is thinning. We call that output a low-resolution cue. It stays off the slide and reaches the lecturer only. The cue has to remain secondary, so the look at the room that triggers elaboration can still lead \cite{an2020ta,holstein2018classroom,vanleeuwen2019what}. Intake is an opt-in pulse, a platform trace already in the session, or, where the room is instrumented, audience motion lag \cite{raca2016sleepers}. An opt-in, one-tap self-report would ask one question at a pause the lecturer marks and keep the aggregate off the slide. The tap depends on willingness to signal, which will typically bias the aggregate toward students who are already engaged. A passive trace, from reactions or a poll already in the session, adds no tap, and it will treat some silences as signal. Classroom deployments that preserve the lecturer's pacing make the same constraint \cite{kazemitabaar2024codeaid}.

The second priority is repair return. Students in our material named peer talk more often than asking the other party, and they described being seen as inattentive as costly, so the hub converts private repair into a shared resource without asking one student to bear the cost of asking. A search or a peer ask can sit in a queue and come back at the next pause as something the lecturer shows. Live annotation systems already return an aggregate at a pause \cite{fang2024edulive}. Question aggregation would cluster near-duplicates and surface a short list at a pause the lecturer already uses, and students decide whether to name themselves. A time-boxed return of a minute or two protects the lecture's rhythm and makes the pacing less flexible. A return after class feeds the next meeting and does not clarify the student today. Instrumenting uptake also risks turning attention into performance. Timing, visibility, and anonymity stay with the lecturers and students who currently do the repair.

The third priority is multimodal coherence support. Friction in our findings often occurred where a slide was too dense, an example was missing, or the concept had no anchor. The hub's task is to hold speech, slide, and material together for both sides when the primary anchor is not landing. A suggestion sidebar would offer another example or a simpler wording from the lecturer's own materials, and the lecturer decides whether to reach for it. Reaching for it means looking at the sidebar, which competes with looking at the room. The lecturer would voice a cue already in use, and the system would pull the next anchor from those materials into a slot agreed in advance. A restatement on the student's own device can help in the moment. The design risk is that the lecturer never learns which passages needed restating, so the next meeting cannot use that information. Any student-facing restatement should leave a trace the lecturer can use, consistent with guidance on interpretable support and preserved agency \cite{amershi2019guidelines}.

\begin{figure*}[t]
\centering
\includegraphics[width=4.8in]{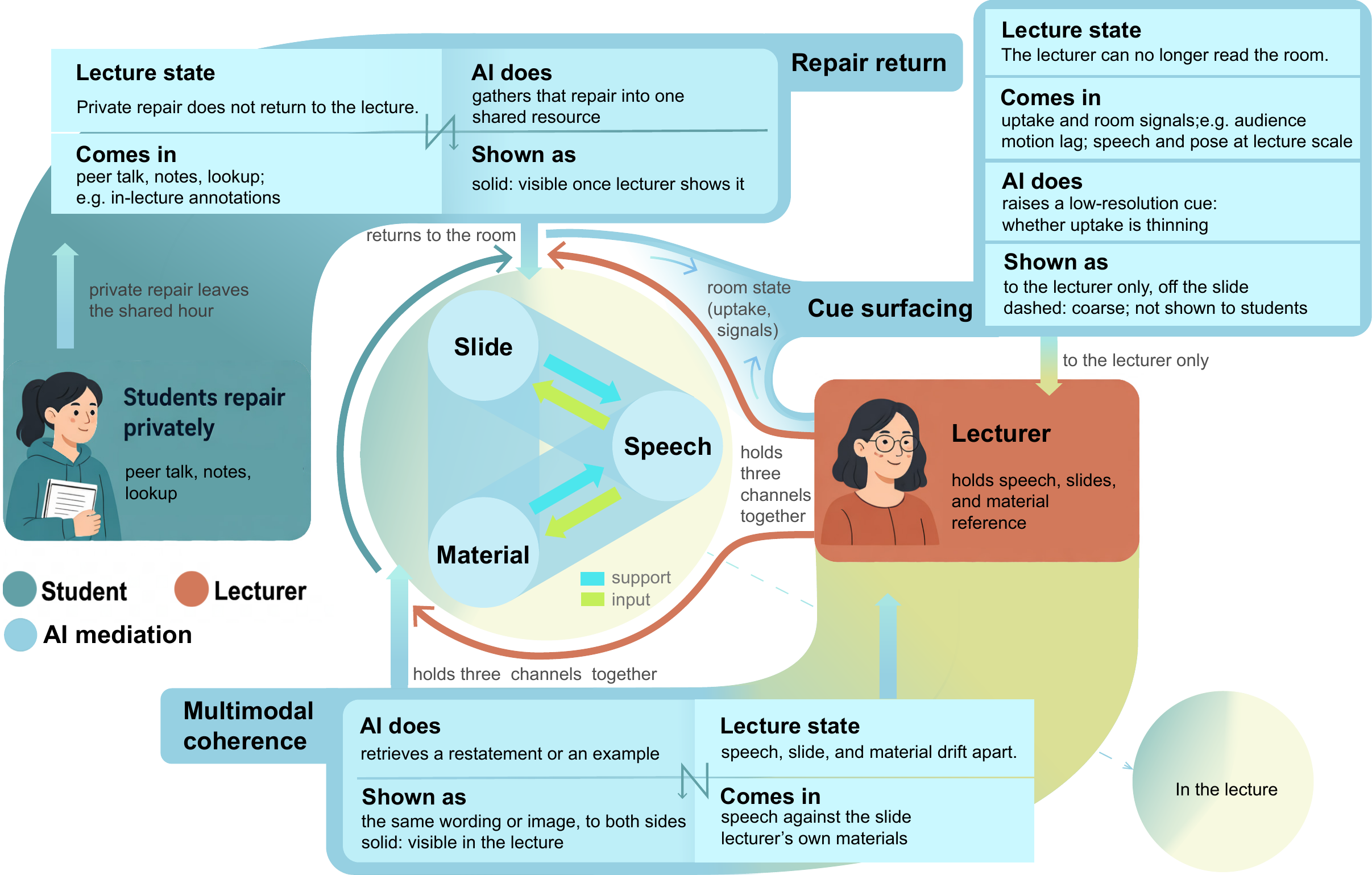}
\caption*{\textbf{Fig. 2.} AI hub attached at the three breaks in the drift cycle (Figure 1). Each module names the lecture state, what comes in, what the layer does, and where that output is shown.}
\end{figure*}

Two further orientations fit the same findings. One places AI on delivery, so the system carries part of the slide explanation and the lecturer can stay with the room, pausing the system when a question needs the lecturer. The other places an opt-in prompt after the session, so private repair can come back as material for the next meeting.

\subsection{Evaluating Mediation Candidates}

These priorities are the questions for a later deployment (Table 3). A feature that meets them can be tested later, while the lecturer continues to integrate speech, slide, and room. A feature that misses one of them is likely to move repair work from one place to another.

Automatic slide generation shows the split inside one feature. It can decide the slide, or offer an anchor the lecturer accepts, rejects, or adjusts. The two can look alike in a demo. The findings support the second. Table 3 pairs each priority with one pattern that keeps the lecturer in the loop and one that cuts the lecturer out of it.

\begin{table*}[t]
\centering
\small
\caption*{\textbf{Table 3.} Mediation candidate evaluation matrix. The three design priorities developed from our findings are reframed as questions for a later deployment, with examples of patterns that support lecturer--student repair and examples of patterns that cut the lecturer out of the loop.}
\begin{minipage}{\linewidth}
\centering
\begin{tabularx}{\textwidth}{@{}>{\RaggedRight\arraybackslash}p{3.3cm} >{\RaggedRight\arraybackslash}X >{\RaggedRight\arraybackslash}X >{\RaggedRight\arraybackslash}X@{}}
\toprule
\textbf{Design priority} & \textbf{Evaluation question} & \textbf{Mediation pattern (preserves repair)} & \textbf{Pattern that cuts the lecturer out} \\
\midrule
Cue surfacing\newline without taking over coverage & Does the feature add a cue channel without competing for the slide channel? & Low-bandwidth uptake made visible to the lecturer & Auto-generated summary delivered to students with no lecturer review \\
Repair return & Does it convert private student repair into a shared resource without exposing any single student? & Anonymized question clusters surfaced at planned in-session moments & Direct LLM Q\&A for students with no path back to the lecturer \\
Multimodal\newline coherence support & Does it hold speech, slide, and material together for both sides, without taking the lecturer out of the cycle? & Anchor suggestions available in the lecture cycle to both sides & Auto-generated slides pushed live to students \\
\bottomrule
\end{tabularx}
\end{minipage}
\end{table*}

\subsection{The Attachment Problem beyond the Lecture}

The paired interviews treat that invisible work as a design resource, as cooperative design has long argued \cite{bodker2006thirdwave,ehn2008participation,greenbaum1991design}. Automation-first debates have foregrounded content delivery and evaluation \cite{selwyn2019should,selwyn2022future,selwyn2025prompting}. Foregrounding repair points design toward systems that support the labor people already perform. Replacement of that labor is not a design goal. Classroom deployments already place AI with the teacher in live instruction \cite{an2020ta,holstein2018classroom,holstein2019codesigning,kazemitabaar2024codeaid,yang2023pairup}. Those systems amplify cues the teacher can already use. The placements here attach to repair that currently leaves no public trace, so the work stays with the lecturers and students who perform it.

The same feature, repair at the seams of several channels by people whose visible output is not the work, is already familiar where HCI keeps a shared representation legible. Tools that measure artifact throughput miss the negotiation through which collaborators keep that representation in view \cite{frich2019mapping}.

\section{Limitations}

We analyzed seven matched dyads in English-medium art and design lectures at one institution. The next comparison is whether the same tightening and private-repair loop appears in other lecture sites. We did not record how long each lecturer had taught the observed module. A later pairing can record that tenure, so familiarity with the material can sit alongside the interviews. The next design step is to attach a mediation layer at one of the three points, with the lecturers and students, and to watch how repair moves once that layer is in the lecturer's view.

\section{Conclusion}

Educational AI still treats the job as tutoring and explanation that can leave the classroom hour. In seven lecturer--student dyads, lecturers tightened as uptake cues thinned, and that tightening closed openings for clarification. Students continued the work with peers, notes, and external media, in channels the lecturer never saw. A hub on that loop attaches at the three breaks: a cue to the lecturer only, private repair returned as something she can show, and a wording or image from her own materials in the shared field. This specifies for HCI an attachment problem in live multimodal teaching: where a system should sit in the lecturer--student loop so that this repair remains available to those who currently perform it.

\noindent\textbf{Acknowledgments.}\ The lecturers and students who took part in the interviews made this study possible. This study was funded by the University Grants Committee (Hong Kong).

\noindent\textbf{Disclosure of Interests.}\ The authors have no competing interests to declare that are relevant to the content of this article.